\documentclass[aps,prl,twocolumn,amsmath,amssymb,superscriptaddress,floatfix,longbibliography]{revtex4-2}

\usepackage{graphicx} 
\usepackage{bm} 
\usepackage{xcolor}
\usepackage{physics}
\usepackage[normalem]{ulem}
\usepackage{cancel}
\usepackage{xr-hyper}
\usepackage{hyperref}

\begin{document}
\title{Long-Time Energy Storage in Topological Quantum Batteries across Dynamical Quantum Phase Transitions under Non-Hermitian Charging}

\author{Ling-feng Zhang}
\affiliation{ \textit Department of Physics, City University of Hong Kong, Kowloon, Hong Kong, China}
\author{ Wing Chi Yu }
\email{wingcyu@cityu.edu.hk}
\affiliation{ \textit Department of Physics, City University of Hong Kong, Kowloon, Hong Kong, China}

\date{\today}

\begin{abstract}
Quantum criticality can shape energy storage in quantum batteries, but the role of dynamical criticality beyond equilibrium phase transitions remains unclear. We study a Hermitian Su--Schrieffer--Heeger (SSH) quantum battery charged by a quench to a non-Hermitian SSH Hamiltonian with an imaginary staggered chemical potential. Non-Hermiticity separates the boundary of dynamical quantum phase transitions (DQPTs) from the equilibrium topological and parity-time ($\mathcal{PT}$) symmetry breaking boundaries. DQPTs persist in the partially $\mathcal{PT}$-broken phase while the critical modes retain real energies, and disappear when these modes enter the imaginary-energy sector. The long-time-averaged normalized stored energy and Loschmidt rate exhibit nonanalyticities in their parameter derivatives at this dynamical boundary, distinct from those at equilibrium phase boundaries. These results extend the connection between quantum criticality and battery charging beyond equilibrium transitions, revealing a distinct role of DQPTs in long-time energy storage.
\end{abstract}

\maketitle

\textit{Introduction---} 
Quantum batteries are finite quantum systems in which energy is deposited, stored, and subsequently extracted through controlled quantum dynamics \cite{AlickiFannes2013,Binder_2015,PhysRevLett.118.150601,RevModPhys.96.031001}. Their performance is commonly characterized by the stored energy, charging power, extractable work, and the fluctuations of these quantities. A central goal is to use quantum coherence, correlations, and collective interactions to improve performance relative to independent charging protocols \cite{Hovhannisyan2013,PhysRevLett.118.150601,PhysRevB.98.205423,PhysRevLett.122.047702,PhysRevB.99.035421,JuliaFarre2020,PhysRevE.102.052109,PhysRevLett.128.140501,PhysRevLett.129.130602,PhysRevLett.131.030402}. Proposed many-body architectures now range from interacting spin chains and many-body-localized batteries to dissipative and topological platforms \cite{Binder_2015,PhysRevLett.120.117702,PhysRevA.97.022106,PhysRevB.100.115142,PhysRevLett.122.210601,PhysRevLett.125.236402,Zhao2022,PhysRevLett.132.210402,PhysRevLett.134.180401}. These many-body platforms also raise the question of how equilibrium and nonequilibrium phase transitions affect energy storage and charging performance.

Quantum criticality offers a promising route to controlling energy storage. Near an equilibrium quantum phase transition, gap closing and the associated restructuring of eigenstates can strongly modify a battery's response to a quench. Critical signatures have therefore been reported in the stored energy, extractable work, and charging dynamics of spin-chain and topological quantum batteries \cite{Barra_2022,PhysRevLett.133.197001,PhysRevLett.134.180401,GRAZI2025116383,en18236116}. In particular, for integrable spin batteries, the long-time or thermodynamic-limit charging behavior can depend strongly on whether the charging protocol crosses an equilibrium phase boundary \cite{PhysRevLett.133.197001}.

Criticality can also emerge dynamically after a sudden quench. A dynamical quantum phase transition (DQPT) is marked by zeros of the many-body Loschmidt amplitude and the resulting nonanalyticities in its rate function at critical times \cite{Heyl2013,PhysRevLett.115.140602,PhysRevLett.120.130601,Heyl2018}. DQPTs have also been investigated in long-time order parameters \cite{ZB2016,PhysRevB.96.134427,PhysRevLett.120.130601} and the relaxation behavior of the correlation functions \cite{PhysRevB.94.214301,Nandy_2018,PhysRevB.105.104303,PhysRevB.108.014303}. 
Here we focus on DQPTs defined by nonanalyticies of the Loschmidt rate. Recent studies have begun to relate DQPTs to quantum-battery operation, showing that, in translationally invariant free-fermion models, critical modes can serve as distinct charging channels and that dynamical criticality may leave signatures in both short- and long-time stored energy \cite{42rw-l31q,liu2026dynamicalcriticalityenergystoragesingularities}. Specifically, Refs. \cite{42rw-l31q,liu2026dynamicalcriticalityenergystoragesingularities} showed that the DQPT condition is equivalent to perfect normalized charging of the critical mode. In Ref. \cite{liu2026dynamicalcriticalityenergystoragesingularities}, although a nonanalyticity of long-time-averaged stored energy appears at the parameter value where a DQPT first occurs as the control parameter is varied, the equilibrium and dynamical critical points coincide in the transverse-field Ising model, making the origin of this nonanalyticity unclear. By contrast, Ref. \cite{42rw-l31q} studied a one-dimensional spin-$1/2$ XX chain with anisotropic four-spin interactions and attributed the nonanalyticity in the long-time-averaged stored energy to the equilibrium phase transition rather than to dynamical criticality. Whether dynamical criticality survives in the long-time-averaged stored energy is conceptually nontrivial, based on a long-time average usually removes the detailed temporal oscillations. Determining what information about the critical mode and its critical time survives this averaging is therefore an important problem in nonequilibrium quantum thermodynamics.

Meanwhile, non-unitary dynamics involving dissipation due to coupling to external environments have garnered significant attention \cite{10.21468/SciPostPhysLectNotes.99}. An important class of such dynamics is governed by non-Hermitian Hamiltonians \cite{Ashida02072020}, which arise naturally in open quantum systems, specifically in the no-click limit of monitored evolution \cite{Daley04032014} or in systems with gain and loss \cite{El-Ganainy2018,doi:10.1126/science.aar7709}. Non-Hermiticity substantially enriches the phase transitions and criticality in equilibrium \cite{PhysRevA.94.053615,Ashida2017,PhysRevX.8.031079,PhysRevLett.121.086803,10.21468/SciPostPhys.7.5.069,PhysRevLett.123.123601,PhysRevLett.125.260601,PhysRevResearch.2.033069,RevModPhys.93.015005,PhysRevB.105.205125,Zhang2025-ub} and nonequilibrium \cite{PhysRevLett.105.015702,PhysRevLett.110.195301,PhysRevLett.120.185301,PhysRevA.98.022129,PhysRevLett.121.203001,Dóra2019,PhysRevLett.123.090603,PhysRevResearch.2.033018,Hamazaki2021,Zhou_2021,PhysRevLett.127.055301,PhysRevA.105.022220,PhysRevB.106.054308,PhysRevX.13.021007,PhysRevB.107.184311,PhysRevB.107.L020403,SciPostPhys.14.5.138,PhysRevLett.131.156501,PhysRevLett.132.220402,92w1-71rt,h11w-kys5,vvf8-ktpq}. In particular, the lack of consensus on the mathematical formulation of non-Hermitian quantum dynamics has led to biorthogonal and self-normalized formulations of DQPTs \cite{PhysRevA.98.022129,PhysRevB.106.054308,PhysRevLett.132.220402,92w1-71rt}.  Recently, non-Hermitian charging has been shown to enhance the performance of interacting quantum batteries \cite{PhysRevA.109.042207}. A separate study of a non-Hermitian Su-Schrieffer-Heeger (SSH) single-particle quantum battery also found that topological edge states can enhance both short- and long-time charging performance. The edge states undergo $\mathcal{PT}$ symmetry breaking before the bulk states and consequently acquire purely imaginary eigenenergies \cite{4klp-kw27}. Nevertheless, these developments have focused primarily on charging enhancement, topology, and spectral properties. The relation between non-Hermitian DQPTs and energy-storage observables remains largely unexplored, particularly whether the long-time-averaged stored energy retains signatures of dynamical criticality associated with a DQPT.

In this Letter, we study the short- and long-time behavior of a Hermitian SSH quantum battery charged by a quench to a non-Hermitian SSH Hamiltonian with gain and loss. We characterize the charging process using the normalized stored energy and the Loschmidt rate function. Under non-Hermitian charging, the DQPT boundary does not coincide with the equilibrium phase boundary and is instead closely tied to the spectrum of the charging Hamiltonian. We find that dynamical criticality appears in both critical modes and long-time-averaged quantities. At the mode-resolved level, the critical modes exhibit a vanishing return probability, maximal normalized stored energy, and zero instantaneous charging power at the critical times. For long-time-averaged observables, nonanalyticities in the derivatives of the stored energy and the Loschmidt rate function identify the parameter boundaries of DQPTs. These results show that non-Hermitian charging enables energy-storage observables of a Hermitian quantum battery to reveal both equilibrium and dynamical criticality, providing a framework for understanding the influence of dynamical criticality on quantum battery charging.

\begin{figure}[!tb]
    \centering\includegraphics[width=\columnwidth]{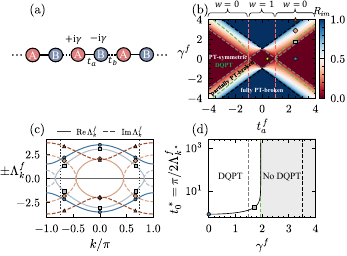}
    \caption{(a) Schematic diagram of the SSH chain with each unit cell containing a site A and a site B. The intra-cell (inter-cell) hopping $t_a$ ($t_b$) is denoted by the black solid (dashed) line. The red (blue) circles denote sites with opposite on-site imaginary potential $\pm i\gamma$. (b) Equilibrium and dynamical phase diagrams of the post-quench non-Hermitian SSH Hamiltonian. Red dashed lines separate the topological phase with winding number $W=1$ from the trivial phase with $W=0$. Gray dashed lines separate the $\mathcal{PT}$-symmetric and partially $\mathcal{PT}$-broken regions, while black dashed lines separate the partially and fully $\mathcal{PT}$-broken regions. Green dashed lines mark the boundaries between regions with and without DQPTs for quenches from the initial Hamiltonian with $t_a^i=0.4$, $t_b^i=1$, and $\gamma^i=0$, indicated by the yellow star. The background color shows the fraction of eigenenergies with nonzero imaginary parts. (c) Energy spectra across the first Brillouin zone for four representative parameter sets. Dotted vertical lines mark the DQPT critical momenta [Eq. (\ref{eq:kstar})], which are independent of $\gamma^f$. (d) First DQPT critical time. Markers in (c) and (d) correspond to those in (b).}
    \label{fig1}
\end{figure}

\textit{Model and phase diagram---}
The Hamiltonian of a non-Hermitian SSH chain with an imaginary staggered chemical potential reads
\begin{align}\label{eq:real_ham}
\begin{split}
    H = &\sum_{j=1}^{N}\Big(t_a c^{\dagger}_{j,A} c_{j,B} + t_b c^{\dagger}_{j,B} c_{j+1,A}+ \text{H.c.}\Big)\\
    &+i\gamma \sum_{j=1}^{N}\Big(c^{\dagger}_{j,A} c_{j,A} - c^{\dagger}_{j,B} c_{j,B}\Big),
\end{split}
\end{align}
where $N$ is the number of unit cells, $A$ and $B$ denote the two sublattices, $t_a$ and $t_b$ are the intra- and inter-cell hopping parameters, $\gamma$ denotes the strength of the imaginary potential [see Fig.\ref{fig1} (a)]. The model has $\mathcal{PT}$-symmetry, where $\mathcal{P}$ is the parity operator defined as $\mathcal{P}c_{j,A}\mathcal{P}=c_{N-j+1,B}$, $\mathcal{P}c_{j,B}\mathcal{P}=c_{N-j+1,A}$ and $\mathcal{T}$ is the anti-unitary time-reversal operator defined as $\mathcal{T}i\mathcal{T}=-i$. Hereafter, we set $t_b=1$ as the energy unit. Unless otherwise specified, the system at half-filling and periodic boundary condition is considered.

We consider a quench charging process: Suppose that the system is initially prepared as the ground state of the Hamiltonian $H^i\equiv H(\lambda^i)$, we investigate the charging dynamics by suddenly changing the Hamiltonian to $H^f\equiv H(\lambda^f)$, where $\lambda^{i/f}$ is chosen as $(t_a^{i/f},\gamma^{i/f})$. Since the model is translationally invariant and quadratic, each momentum sector evolves independently, the charging process can be decoupled into independent charging channel for each momentum sector. Given a ground state of $H^i$ as an initial quantum state $\ket{\psi(0)}=\prod_k \ket{\psi_k(0)}$, the normalized stored energy per unit cell and its long-time average are defined as
\begin{eqnarray}
\Delta E(t) = \int_{-\pi}^{\pi} \frac{dk}{2\pi}\Delta E_k(t),
\label{eq:storedE}
\end{eqnarray}
where 
\begin{equation}
    \Delta E_k(t) = \bra{\psi_k(t)}H_k^{i,\text{norm}}\ket{\psi_k(t)}-\bra{\psi_k(0)}H_k^{i,\text{norm}}\ket{\psi_k(0)},
\end{equation}
and
\begin{eqnarray}
       \overline{\Delta E} = \lim_{T\rightarrow\infty}\frac{1}{T}\int_{0}^T\Delta E(t) dt,\label{eq:LTStoredE}
\end{eqnarray}
respectively. In the above, $H^{i,\text{norm}}_k$ is the initial momentum-space Hamiltonian normalized by $H^{i,\text{norm}}_k=(2H^i_k-(E^i_{\text{max}}+E^i_{\text{min}})I)/(E^i_{\text{max}}-E^i_{\text{min}})$, where $E^i_{\text{min}}$ and $E^i_{\text{max}}$ are the lowest and highest energy levels of $H_k^i$, respectively, and $I$ is the identity matrix. The normalization confines the spectrum to the interval $[-1, 1]$ \cite{PhysRevA.104.032207,PhysRevA.109.042207}. 

We also consider the Loschmidt rate and its long-time average, which are defined as
\begin{align}
     LR(t) &= -\frac{1}{N }\ln |\braket{\psi(0)}{\psi(t)}|^2,\\
     \overline{LR} &= \lim_{T\rightarrow\infty}\frac{1}{T}\int_0^T LR(t) dt.\label{eq:LTLR}
\end{align}
Note that in Eq. (\ref{eq:LTLR}), the logarithm of Loschmidt echo is taken before time averaging. The nonanalyticities of the Loschmidt rate as a function of time signal DQPTs. In Hermitian systems, the long-time-averaged Loschmidt echo and the rate function constructed from it have been used to identify nonequilibrium quantum phase transitions \cite{PhysRevB.100.184313}. Time-averaged Loschmidt echoes and late-time string observables also retain signatures of equilibrium quantum critical points \cite{PhysRevB.107.064105}. In non-Hermitian systems, short- and long-time-averaged Loschmidt echoes and their associated rate functions have been used to detect exceptional points \cite{PhysRevA.110.012226}. Throughout this work, the initial Hamiltonian we considered is Hermitian, while the charging Hamiltonian is non-Hermitian. Since the associated state is constructed in the eigenbasis of the initial Hamiltonian \cite{Brody_2014,PhysRevLett.132.220402}, it coincides with the right state. The self-normalized and biorthogonal definitions therefore yield identical results. Detailed calculations can be found in the Supplemental Material (SM) \cite{SupplementalMaterials}. 

We first present the equilibrium and dynamical phase diagrams of the non-Hermitian SSH model, in which the former one has been intensively studied. As shown in Fig. \ref{fig1} (b), the equilibrium phase diagram features two types of transitions: $\mathcal{PT}$ and topological transitions. The $\mathcal{PT}$ transitions separate three regions. For $|\gamma^f|<\bigl||t_a^f|-1\bigr|$, the spectrum $\pm\Lambda_k^f$ is real throughout the Brillouin zone, and the system is in the $\mathcal{PT}$-symmetric phase. For $|\gamma^f|>|t_a^f|+1$, the spectrum is purely imaginary throughout the Brillouin zone, corresponding to the fully $\mathcal{PT}$-broken phase. In the intermediate region, $\bigl||t_a^f|-1\bigr|<|\gamma^f|<|t_a^f|+1$, momentum sectors with real and purely imaginary energies coexist and are separated by two exceptional points. This defines the partially $\mathcal{PT}$-broken phase [see the ratio of imaginary eigenvalues  in the whole spectrum $R_{im}$ in Fig.~\ref{fig1}(b) and  typical spectra in Fig.~\ref{fig1}(c)]. The topological transitions separate the topological phase, $|t_a^f|<1$, from the trivial phase, $|t_a^f|>1$ \cite{PhysRevA.87.012118,PhysRevB.97.045106}. Under open boundary conditions, the topological phase supports a pair of edge modes with purely imaginary energies $\pm i\gamma^f$.

In addition to the equilibrium phase boundaries above, we identify a DQPT boundary that depends on the initial quench parameters, with $t_a^i=0.4,\gamma^i=0$ considered in Fig. \ref{fig1}(b). In the Hermitian limit ($\gamma^f=0$), this boundary coincides with the topological phase boundary at $|t_a^f|=1$. This agrees with the established connection between DQPTs and topology in the settings studied in Refs. \cite{PhysRevB.91.155127,PhysRevB.97.134306,PhysRevB.110.054312,Carapeto-Carmelo2025-ye}, where a change in the equilibrium topological invariant across a quench guarantees the occurrence of DQPTs. DQPTs thus provide a dynamical signature of the underlying topological change.

For nonzero $\gamma^f$, however, the DQPT boundary no longer coincides with the topological phase boundary. At fixed $t_a^f$, the critical momentum $k^*$ remains unchanged as $\gamma^f$ varies, since
\begin{equation}
    \cos k^*=-\frac{t_a^i t_a^f+t_b^i t_b^f}{t_a^i t_b^f+t_b^i t_a^f}.  \label{eq:kstar} 
\end{equation}
By contrast, the critical times
\begin{equation}
    t_n^*=\frac{\pi(2n+1)}{2\Lambda_{k^*}^f},\qquad n=0,1,2,\ldots
\end{equation}
increase and diverge as $\Lambda_{k^*}^f$ approaches zero from the real-spectrum side [Fig.~\ref{fig1}(d)]. Once $\Lambda_{k^*}^f$ becomes purely imaginary, these solutions no longer correspond to real critical times, and DQPTs disappear. The disappearance of DQPTs is therefore controlled by the spectral transition at the critical momentum. This illustrates how non-Hermiticity can separate the DQPT boundary from the underlying topological phase boundary \cite{PhysRevLett.132.220402,92w1-71rt}. In the Hermitian SSH model, ground-state quenches between distinct gapped topological phases guarantee DQPTs \cite{PhysRevB.91.155127}. Here, non-Hermiticity removes this guarantee. DQPTs disappear when the critical modes enter the imaginary-energy sector, even though the quench still connects distinct topological phases. Wang et al. identified real post-quench energy at the critical momentum as a condition for DQPTs \cite{wang2026gaugeinvariantnonhermitianquantumtheory}. In our model, this condition allows DQPTs to persist in the partially $\mathcal{PT}$-broken phase. We further show that their disappearance produces a nonanalytic signature in the long-time-averaged stored energy below.

\begin{figure}[!tb]
    \centering
    \includegraphics[width=\columnwidth]{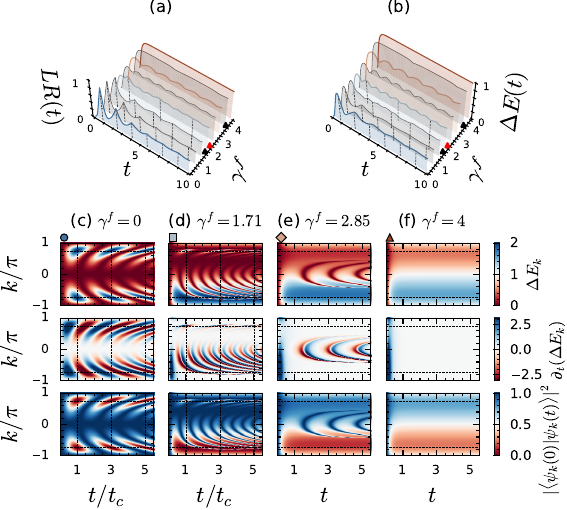}
    \caption{
    Short-time dynamics of (a) the Loschmidt rate and (b) the normalized stored energy. Black and red triangles indicate the $\mathcal{PT}$ and DQPT boundaries, respectively. Black dashed lines are the critical times. (c)--(f) Mode-resolved normalized stored energy, instantaneous power, and return probability for four representative parameter sets. The markers correspond to those in Fig.~\ref{fig1}(b). Horizontal black dashed lines indicate the critical momenta, while vertical black dashed lines indicate the DQPT critical times. Here, $t_a^f=2.5$.
    }
    \label{fig2}
\end{figure}

\textit{Signatures of dynamical criticality in short-time---}
We investigate how DQPTs manifest during charging. As shown in Figs.~\ref{fig2}(a) and (b), the Loschmidt rate $LR(t)$ and the normalized stored energy $\Delta E(t)$ exhibit distinct dynamics for quenches into different regions. The two quantities show similar overall behavior, but $\Delta E(t)$ remains smooth even when $LR(t)$ becomes nonanalytic. For quenches into the $\mathcal{PT}$-symmetric region that supports DQPTs, clear nonanalyticities appear in $LR(t)$. $\Delta E(t)$ exhibits similar oscillations, although its peaks do not generally coincide with the DQPT critical times. In the partially $\mathcal{PT}$-broken region with DQPTs, the $LR(t)$ nonanalyticities persist, but the critical times increase. Oscillations in both quantities are suppressed as contributions from modes with purely imaginary energies saturate. In the partially $\mathcal{PT}$-broken region without DQPTs, $LR(t)$ remains smooth, and the oscillations are further suppressed as the fraction of imaginary-energy modes increases. In the fully $\mathcal{PT}$-broken region, both quantities rapidly approach plateaus. These dynamical signatures of $\mathcal{PT}$ transitions are consistent with previous results for the non-Hermitian XY and XYZ model \cite{PhysRevA.110.012226}.

The mode-resolved dynamics clarify these observations. In both Hermitian and non-Hermitian cases with DQPTs [Figs.~\ref{fig2}(c) and 2(d)], each critical mode has vanishing return probability, maximum normalized stored energy, and zero instantaneous power at the critical times. Contributions from noncritical modes, however, generally obscure these signatures in the total stored energy. These results are consistent with previous studies of Hermitian free-fermion systems with pairing terms \cite{42rw-l31q,liu2026dynamicalcriticalityenergystoragesingularities}. Furthermore, we find that the maximum total stored energy and the maximum instantaneous power $\partial_t(\Delta E)$ exhibit weak signatures of the phase boundaries discussed. Instead, the latter depends mainly on the distance in the parameter space between the initial and final Hamiltonian (see SM \cite{SupplementalMaterials} for details).

For nonzero non-Hermiticity [Figs.~\ref{fig2}(d)--(f)], normalized states in momentum sectors with purely imaginary post-quench energies approach stationary states, and their contributions cease to oscillate. The mode-resolved stored energy also becomes asymmetric about $k=0$. As the non-Hermiticity increases, modes with purely imaginary energies first appear at large $|k|$, and the imaginary-energy sector extends toward smaller $|k|$ [Fig. \ref{fig1}(c)]. Once this sector includes the critical modes, DQPTs and their associated dynamical signatures disappear.

\begin{figure}[!b]
    \centering\includegraphics[width=\columnwidth]{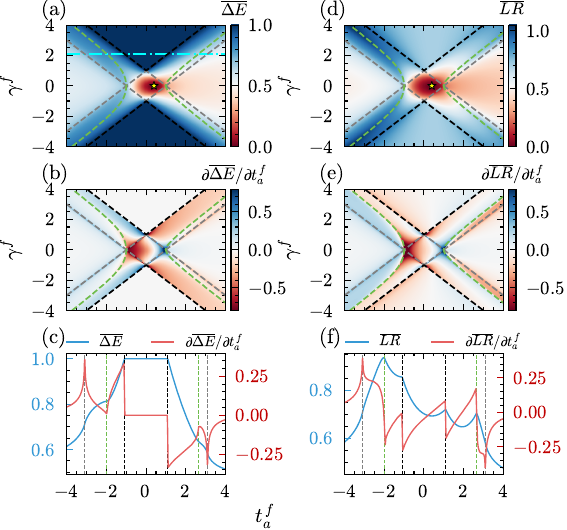}
    \caption{(a) Long-time-averaged normalized stored energy and (b) its derivative with respect to $t_a^f$. (d) Long-time-averaged Loschmidt rate and (e) its derivative with respect to $t_a^f$. (c) and (f) Line cuts along the cyan dash-dotted line. Dashed vertical lines mark the theoretical transition boundaries, color-coded as in Fig. \ref{fig1}(b).}
    \label{fig3}
\end{figure}

\textit{DQPTs revealed by long-time averages---}
Figures~\ref{fig3} (a--c) show the long-time-averaged normalized stored energy and its derivative with respect to $t_a^f$.
In the Hermitian limit, $\partial \overline{\Delta E}/\partial t_a^f$ exhibits pronounced nonanalytic behavior at $|t_a^f|=1$, identifying both the topological transition and DQPT. For $\gamma^f\neq 0$, nonanalytic features appear at the $\mathcal{PT}$-transition boundaries and the DQPT boundary within the partially $\mathcal{PT}$-broken region, rather than along the topological transition lines. As shown in Figs.~\ref{fig3} (d--f), the long-time-averaged Loschmidt rate exhibits the same signatures of $\mathcal{PT}$ transitions and DQPTs. These results show that dynamical criticality is reflected in long-time-averaged observables. Further discussion of the mode-resolved origin of dynamical criticality is provided in the SM \cite{SupplementalMaterials}.

In addition, quenches across phase boundaries yield larger stored energy than those within the same phase [see Fig.~\ref{fig3} (a)]. The long-time-averaged stored energy reaches its maximum when the post-quench Hamiltonian lies in the fully $\mathcal{PT}$-broken region, highlighting the role of the imaginary spectrum in enhancing the quantum battery's performance \cite{4klp-kw27}. In this region, the normalized stored energy approaches one at long times, corresponding to half of the battery's capacity (see SM \cite{SupplementalMaterials} for details).

\begin{figure}[!tb]
    \centering\includegraphics[width=\columnwidth]{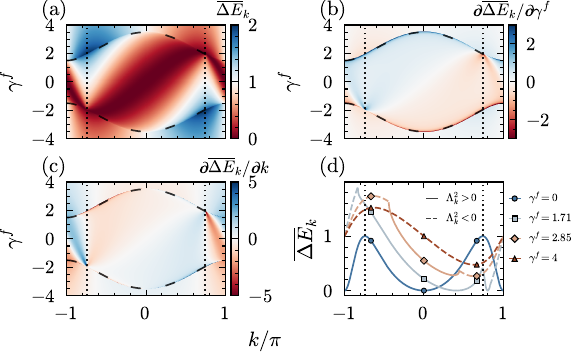}
    \caption{(a) Mode-resolved long-time-averaged normalized stored energy and its derivative with respect to (b) $\gamma^f$ and (c) $k$, at $t_a^f=2.5$. Dashed curves mark the exceptional points for $\gamma^f\in[-4,4]$. The mode energies are purely real between these curves and purely imaginary outside them. Dotted lines indicate the critical momenta. (d) Four representative line cuts. Solid (dashed) curves correspond to modes with purely real (purely imaginary) energies.}
    \label{fig4}
\end{figure}

Furthermore, we investigate the mode-resolved long-time-averaged normalized stored energy to unveil the transitions in more detail. As shown in Fig. \ref{fig4} (a), for both real and purely imaginary spectra, the mode-resolved normalized stored energy is invariant under $(k,\gamma^f)\to(-k,-\gamma^f)$, despite its possible asymmetry in $k$ at fixed $\gamma^f$. Nonanalytic features also appear at the exceptional points. The sharp changes associated with the first appearance and final disappearance of these features lead to nonanalytic behavior in $\partial \overline{\Delta E}/\partial \gamma^f$. Figures~\ref{fig4}(b) and (c) show that the mode-resolved stored energy changes sharply when the critical modes enter the imaginary-energy sector and cease to support DQPTs, also producing nonanalytic behavior in $\partial \overline{\Delta E}/\partial \gamma^f$. For $\gamma^f>0$, this behavior arises mainly from modes with positive $k$, whereas for $\gamma^f<0$, it arises mainly from modes with negative $k$. In the Hermitian limit, the critical mode makes the largest contribution to the total stored energy [Fig.~\ref{fig4}(d)] \cite{liu2026dynamicalcriticalityenergystoragesingularities}. A small nonzero $|\gamma^f|$ makes the mode contributions asymmetric in $k$, shifting the largest contribution away from the critical mode. 

\textit{Conclusion and outlook---} We show that dynamical criticality leaves distinct signatures in the long-time energy storage of a Hermitian SSH quantum battery under non-Hermitian quench charging. Non-Hermiticity separates the DQPT boundary from the equilibrium phase boundaries, allowing their signatures in energy storage to be distinguished. DQPTs persist in the partially $\mathcal{PT}$-broken phase while the critical modes retain real energies. Their critical times diverge as these energies approach zero, and DQPTs disappear when the critical modes enter the imaginary-energy sector. Although noncritical modes obscure the critical-time signatures in the total normalized stored energy in the short-time dynamics, derivatives of its long-time average remain nonanalytic at the DQPT boundary. The long-time-averaged Loschmidt rate exhibits corresponding signatures. These findings extend the connection between criticality and quantum-battery charging beyond equilibrium transitions, showing that dynamical criticality remains relevant to energy storage even after long-time averaging. Future work could examine whether the Loschmidt amplitude spectrum \cite{Wong2022-rg} and the real-space order parameters \cite{Hui2026-nv,Hui2026-in,Yu2021-gk}, which distinguish hidden phases sharing the same winding number \cite{Yu2021-gk,Hui2026-in}, display analogous signatures in their long-time averages. It would also be interesting to study whether and how these fingerprints are affected by interactions, which couple the momentum modes, and by extended hoppings.

\textit{Acknowledgments---}We acknowledge financial support from City University of Hong Kong (Grant No. 9610438). 

\bibliography{apssamp}


\end{document}